\makeatletter
\def\input@path{{styles/}{figs/}}
\makeatother
\documentclass[aip,jcp,reprint,floatfix]{revtex4-2}

\usepackage{xspace}
\usepackage{hyperref}
\usepackage{setspace}
\usepackage{algorithm}
\usepackage{algpseudocode}
\usepackage[normalem]{ulem} 
\usepackage{xcolor}

\newcommand{\RG}{$\mathcal{R}^2(\omega)$\xspace}
\newcommand{\FW}{$\mathcal{F}(\omega)$\xspace}
\newcommand{\Bsuper}{^{\text{\scalebox{0.75}{[B]}}}}
\newcommand{\Fsuper}{^{\text{\scalebox{0.75}{[F]}}}}

\newcommand{\VPAAAsuper}{^{\text{\scalebox{0.75}{[VP-AAA]}}}}
\newcommand{\iafoursup}{^{\text{\scalebox{0.75}{[iA4]}}}}

\newcommand{\etal}{\textit{et al.}}

\usepackage{amsfonts}
\usepackage{amsmath}
\usepackage{graphicx}
\usepackage{placeins}
\usepackage{bbm}

\newcommand{\eqn}[1]{Eq.~(\ref{#1})}

\newcommand{\eqnn}[2]{Eqs.~(\ref{#1}) and (\ref{#2})}

\usepackage{xcolor}

\begin{document}

\title{Improved efficiency for bosonic and fermionic open-quantum calculations: further exploitation of radius-of-gyration fitting}

\author{Andrew C.\ Hunt}
\email[]{ach221@cam.ac.uk}
\author{Katlyn G.\ Near}
\author{Stuart C.\ Althorpe}
\affiliation{Yusuf Hamied Department of Chemistry, University of Cambridge, Lensfield Road, Cambridge, CB2 1EW, United Kingdom}

\date{\today}

\begin{abstract}
We develop further a recently introduced `A4' method for open quantum dynamics [J. Chem. Phys. \textbf{164}, 084113 (2026)], in which the quantum statistics of the bath are expanded in terms of purely imaginary poles by fitting the path-integral radius of gyration. Here, we improve the efficiency of the fit by exploiting symmetry, weighting it by the spectral density and optimising the pole positions. The improved method (iA4) outperforms all other decomposition methods tested in hierarchical equations of motion (HEOM)  calculations for a Debye bath and a three-mode model of the Fenna--Matthews--Olson complex. For more highly structured spectral densities, direct fitting of the memory kernel can be more efficient, but may miss spectral features that are retained by construction in iA4. We also extend the method to fit the fermionic analogue of the radius of gyration, and show that the use of purely imaginary poles does not halve the width of the hierarchy for particle-exchange coupling, as it does for bosonic displacement coupling. Nevertheless, for a Lorentzian bath, iA4 gives faster convergence than direct fitting of the Fermi function, suggesting that radius-of-gyration fitting may also be advantageous for fermionic baths.
\end{abstract}

\pacs{}

\maketitle 

\section{Introduction}
The dynamics of open quantum systems are of central importance in many areas of physics and chemistry, with applications ranging from chemical reaction rates,\cite{chenQuantumRateDynamics2009} electronic energy transfer in photosynthetic complexes\cite{ishizakiTheoreticalExaminationQuantum2009,jhaQuantumCoherentDynamics2026} and quantum charge transport\cite{fayOriginChiralityInduced2021,jinExactDynamicsDissipative2008} to quantum optics,\cite{wellnitzQuantumOpticsApproach2021} quantum thermodynamics\cite{koyanagiClassicalQuantumThermodynamics2024} and the control of decoherence in quantum devices.\cite{cappellaroPrinciplesControl2006} The breadth of the field and the many theoretical approaches to it are illustrated by reviews\cite{devegaDynamicsNonMarkovianOpen2017,delgado-granadosQuantumAlgorithmsApplications2025,xuColloquiumSimulatingNonMarkovian2026} and a recent special issue of this journal.\cite{chinAlgorithmsSoftwareOpen2025}

A widely used model in open quantum dynamics is that of Caldeira and Leggett,\cite{caldeiraPathIntegralApproach1983} in which an arbitrary system is coupled to a Gaussian bosonic bath via the displacements of its harmonic modes. For fermionic baths, the conventional model involves particle exchange between the system and a reservoir of noninteracting fermions.\cite{jinExactDynamicsDissipative2008,jinNonequilibriumQuantumTheory2010} For bosonic baths, particle-exchange coupling is much less common than displacement coupling, but is used, for example, in models of bosonic particle transport.\cite{amatoNoninteractingManyParticle2020,muraevResonantTransportBosonic2022}

The aim of an open quantum dynamics calculation is usually to obtain the time evolution of the reduced density matrix of the system, without having to compute explicitly the dynamics of the bath. For Gaussian baths, all the information required about the bath is contained in its correlation functions (memory kernels).

Methods for computing numerically exact reduced system dynamics can be grouped broadly into three classes. The first treats the bath degrees of freedom explicitly, using compact representations of the system--bath state or of the underlying Hilbert space, as in multilayer multiconfiguration time-dependent Hartree (ML-MCTDH),\cite{wangThossMultilayer2003,wangMultilayerMulticonfigurationTimeDependent2015} time-dependent density matrix renormalisation group (tDMRG) methods based on chain mappings,\cite{priorEfficientSimulation2010} and the time-dependent numerical renormalisation group (TD-NRG).\cite{andersSchillerRealTime2005} The second eliminates the bath analytically and computes its influence on the system dynamics using methods such as real-time quantum Monte Carlo,\cite{eggerMakLowTemperature1994} QUAPI,\cite{topalerQuantumRatesDouble1994,makriTensorPropagatorIterative1995a,makriTensorPropagatorIterative1995} TTM\cite{cerrilloNonMarkovianDynamicalMaps2014} and process-tensor-based methods.\cite{strathearnEfficientNonMarkovianQuantum2018,pollockNonMarkovianQuantumProcesses2018} The third, on which we focus here, makes use of exponential decompositions of the memory kernels, as in HEOM,\cite{tanimuraTimeEvolutionQuantum1989,tanimuraNumericallyExactApproach2020,baiHierarchicalEquationsMotion2024} DEOM,\cite{yanDissipationEquationMotion2016} (ad)HOPS\cite{suessHierarchyStochasticPure2014,hartmannExactOpenQuantum2017,cittyMesoHOPSSizeinvariantScaling2024,lyndCharacterizingRolePeierls2025} and pseudomodes.\cite{garrawayNonperturbativeDecayAtomic1997,lambertModellingUltrastronglyCoupled2019,parkQuasiLindbladPseudomodeTheory2024} The efficiency of this last class of methods depends crucially on the number of terms required to expand the memory kernels as sums of decaying exponentials. Compact expansions are particularly important at low temperatures, where many poles may be needed to represent the quantum statistics, and for systems coupled to multiple baths, where even a small reduction in the number of terms per bath can greatly reduce the computational cost.

There are broadly two approaches to obtaining such expansions: fitting the entire memory kernel, or expanding the quantum statistics separately from the spectral density. In a recent paper,\cite{huntExploitingPathintegralRadius2026} we introduced a method of the latter type, the `A4' decomposition, which uses a slightly modified version of the Adaptive Antoulas--Anderson (AAA) algorithm\cite{nakatsukasaAAAAlgorithmRational2018} to fit the bosonic path-integral radius of gyration, \RG, to a set of purely imaginary poles. The resulting expansion is similar in form to, but more compact than, the $[N/N]$ Pad\'e decomposition,\cite{huCommunicationPadeSpectrum2010} and takes advantage of the reduction in HEOM hierarchy width afforded by purely imaginary poles for displacement coupling (but not for particle-exchange coupling).

Although highly effective for Debye--Drude spectral densities, A4 becomes less competitive as the number of poles in the spectral density increases, relative to methods that fit the entire memory kernel, such as free-pole HEOM.\cite{xuTamingQuantumNoise2022} This is because the latter methods can combine poles originating from the spectral density and the quantum statistics, whereas A4 retains the two sets of poles separately. However, the number of poles required to represent the quantum statistics in A4 can be reduced by addressing two limitations of the original fitting algorithm. First, the radius of gyration is fitted without regard to the form of the spectral density $J(\omega)$, placing unnecessary emphasis on frequency regions that contribute little to the memory kernel. Second, after projecting the AAA poles onto the imaginary axis, only the expansion coefficients are refitted, leaving the pole positions fixed.

Here, we introduce a more efficient version of A4, which we refer to as iA4, with the aim of extending the range of spectral densities for which A4 is competitive. We weight the fit using a function $\mathcal{W}(\omega)\propto J(\omega)$ to reduce errors in the frequency regions that contribute most to the memory kernel. We also replace the linear least-squares fit with a weighted nonlinear variable projection algorithm,\cite{DifferentiationPseudoInversesNonlinear,golubSeparableNonlinearLeast2003} using the AAA poles projected onto the imaginary axis as initial estimates of the pole positions. We develop the method for both bosonic and fermionic baths.

In Sec.~\ref{bacround}, we review the radius-of-gyration formulation for bosonic baths, extend it to fermionic baths, and discuss the computational advantages of purely imaginary poles. The iA4 algorithm is described in Sec.~\ref{iA4intro}. In Sec.~\ref{results}, we compare iA4 with competing decomposition methods for bosonic and fermionic baths, refining the AAA fits used in the competing methods by variable projection (see Appendix~\ref{weightedvarpro}). We discuss the implications of these results and directions for further work in Sec.~\ref{conclusions}.

\section{Background theory\label{bacround}}
We consider system--bath Hamiltonians of the form\cite{breuerTheoryOpenQuantum2002}
\begin{align}
    \hat{H}=\hat{H}_{\rm s} + \hat{H}_{\rm b} +\hat{H}_{\rm I},
\end{align}
where $\hat{H}_{\rm s}$ is an arbitrary system Hamiltonian, and the bath Hamiltonian is
\begin{align}
    \hat{H}_{\rm b} = \sum_\alpha \hbar\omega_\alpha \hat{a}^\dagger_\alpha\hat{a}_\alpha,
\end{align}
where $\omega_\alpha$ are the bath-mode frequencies and $\hat{a}^{\dagger}_\alpha$ ($\hat{a}_\alpha$) are bosonic or fermionic creation (annihilation) operators. For clarity, we give the expressions below for a single bath; the extension to multiple independent baths (as in the FMO models considered in Sec.~\ref{results}) is straightforward.

For bosonic baths, we use the displacement coupling of the Caldeira--Leggett model,\cite{caldeiraPathIntegralApproach1983} in which
\begin{align}
    \hat{H}_{\rm I}^{\rm [B]} &= \hat{s}\hat{B},\label{HI-bosons}
    \\
    \hat{B} &= \sum_\alpha c_\alpha\sqrt{\frac{\hbar}{2\omega_\alpha}}(\hat{a}_\alpha^\dagger+\hat{a}_\alpha),\label{bosonicBO}
\end{align}
where $\hat{s}$ is an arbitrary Hermitian system operator. The corresponding bosonic spectral density is
\begin{align}
    J^{\rm [B]}(\omega) = \frac{\pi}{2}\sum_{\alpha} \frac{c_\alpha^2}{\omega}\left[\delta(\omega-\omega_\alpha)+\delta(\omega+\omega_\alpha)\right],
\end{align}
where $c_\alpha$ are the coupling constants and the sum is over positive bath-mode frequencies. This coupling does not conserve the number of bath excitation quanta.

For fermionic baths, we use particle-exchange coupling, which conserves the total particle number, with
\begin{align}
     \hat{H}_{\rm I}^{\rm [F]} &= \hat{F}^{\dagger}\hat{c} + \hat{c}^{\dagger}\hat{F},\label{HI-fermions}
    \\
    \hat{F} &= \sum_\alpha t_\alpha^*\hat{a}_\alpha,\label{fermionicBO}
\end{align}
where $\hat{c}$ is a system operator that lowers the particle number by one. The corresponding fermionic spectral density is
\begin{align}
    J^{\rm [F]}(\omega) = \frac{\pi}{\hbar}\sum_{\alpha} |t_\alpha|^2 \delta(\omega-\omega_\alpha),
\end{align}
where $t_\alpha$ are the coupling constants and $\omega_\alpha$ may be positive or negative.\cite{jinExactDynamicsDissipative2008} Unlike the displacement coupling of \eqn{bosonicBO}, in which each mode contributes at both $\pm\omega_\alpha$, the particle-exchange coupling contributes only at $\omega_\alpha$. Hence $J\Fsuper(\omega)$ need not have any symmetry about $\omega=0$.

We assume a factorised initial density matrix,
\begin{align}
    \hat{\rho}(0) = \hat{\rho}_{\rm s}(0)\otimes\hat{\rho}_{\rm b},
\end{align}
where $\hat{\rho}_{\rm b}$ is the equilibrium density matrix of the bath (canonical for the bosonic bath and grand canonical for the fermionic bath). With this initial condition, the reduced density matrix at time $t$ is
\begin{align}
    \hat{\rho}_{\rm s}(t) = {\rm tr}_{\rm b}\{
e^{-i\hat{H}t/\hbar} \hat{\rho}(0)e^{i\hat{H}t/\hbar}
    \}.
\end{align}
The matrix elements of $\hat{\rho}_{\rm s}(t)$ can be expressed as path integrals,\cite{feynmanTheoryGeneralQuantum1963,jinExactDynamicsDissipative2008}
\begin{align}
    \rho_{\rm s}(t;s_t,s_t')= \int\!\mathcal{D}\mathbf{s}\,\mathcal{D}\mathbf{s'}\, \rho_{\rm s}(0;s_0,s_0')F_t[\mathbf{s},\mathbf{s'}]G_t[\mathbf{s},\mathbf{s'}].
    \label{reducedsystemoperator}
\end{align}
Here, $G_t[\mathbf{s},\mathbf{s'}]$ is the real-time system propagator, with $\mathbf{s}$ and $\mathbf{s'}$ denoting forward and backward paths (complex-valued for bosons and Grassmann-valued for fermions). The bath enters entirely through the Feynman--Vernon influence functional $F_t[\mathbf{s},\mathbf{s'}]$, which is determined by the bath correlation functions.\cite{tanimuraNumericallyExactApproach2020,jinExactDynamicsDissipative2008} We consider below how these functions can be expanded efficiently for bosonic and fermionic baths.

\subsection{Bosonic memory-kernel expansion\label{bosonic-rg-expl}}
For bosonic displacement coupling, the bath correlation function is
\begin{align}
    C(t) ={\rm tr}\{\hat{\rho}_{\rm b}\hat{B}(t)\hat{B}\}.
\end{align}
In the original A4 paper,\cite{huntExploitingPathintegralRadius2026} we expanded this function as
\begin{align}
    C(t)  =C_{\rm class}(t) + C_{\rm QF}(t) + C_{\rm QS}(t),
    \label{bosonicCexpansion}
\end{align}
where the classical and quantum fluctuation contributions are
\begin{align}
   C_{\rm class}(t) &=  \frac{1}{\pi\beta}\int{\rm d}\omega\,  \frac{J\Bsuper(\omega)}{\omega}  e^{-i\omega t}, \label{CclassB}
\\
 C_{\rm QF}(t) &= \frac{\hbar}{2\pi}\int{\rm d}\omega\, J\Bsuper(\omega)e^{-i\omega t},
\end{align}
with $\beta=1/(k_{\rm B}T)$, and the quantum statistical contribution is
\begin{align}
  C_{\rm QS}(t) =   \frac{1}{\pi}\int{\rm d}\omega\, J\Bsuper(\omega)  \omega\mathcal{R}^2(\omega) e^{-i\omega t}.
  \label{bosonicCQS}
\end{align}
Here, $\mathcal{R}^2(\omega)$ is the squared radius of gyration of the path integral for a harmonic oscillator of frequency $\omega$,
\begin{align}
    \mathcal{R}^2(\omega) &= \frac{\hbar}{2\omega}\coth\frac{\beta\hbar\omega}{2}-\frac{1}{\beta\omega^2}\nonumber\\
    &= \frac{2}{\beta}\sum_{n=1}^\infty \frac{1}{\omega^2  + {\omega_n\Bsuper}^2},
\end{align}
with the bosonic Matsubara frequencies\cite{matsubaraNewApproachQuantumStatistical1955}
\begin{align}
   \omega_n\Bsuper= \frac{2n\pi}{\beta\hbar}.
\end{align}
For a spectral density with a finite number of poles, only $C_{\rm QS}(t)$ generates infinitely many exponential terms, as a result of the infinite set of poles of $\mathcal{R}^2(\omega)$. The aim of A4 is to obtain a compact expansion of $C_{\rm QS}(t)$ without approximating the spectral density, by fitting $\mathcal{R}^2(\omega)$ to the form\cite{huntExploitingPathintegralRadius2026}
\begin{align}
    \mathcal{R}^2(\omega) \approx \mathcal{R}_{\rm A4}^2(\omega) = k_0 + \sum_{n=1}^N\frac{k_n}{\omega^2+\eta_n^2}.
\end{align}
This expansion has the same form as the $[N/N]$ Pad\'e decomposition,\cite{huCommunicationPadeSpectrum2010,huPadeSpectrumDecompositions2011} but in A4 the parameters are obtained by fitting over a range of frequencies, rather than by matching the expansion about $\omega=0$.
\subsection{Fermionic memory-kernel expansion\label{fermionic-rg-expl}}
The particle-exchange coupling in \eqnn{HI-fermions}{fermionicBO} gives rise to two bath correlation functions,
\begin{align}
    C^-(t)&={\rm tr}\{\hat{\rho}_{\rm b}\hat{F}(t)\hat{F}^\dagger\},\label{Cminus}\\
    C^+(t)&={\rm tr}\{\hat{\rho}_{\rm b}\hat{F}^\dagger(t)\hat{F}\}.
\end{align}
Writing $\sigma\in\{+,-\}$,\cite{jinExactDynamicsDissipative2008,hartleDecoherenceLeadinducedInterdot2013} we expand these functions as
\begin{align}
    C^{\sigma}(t) = C^\sigma_{\rm QF}(t) + C^{\sigma}_{\rm QS}(t),
    \label{fermionicCexpansion}
\end{align}
where the quantum fluctuation and quantum statistical contributions are
\begin{align}
    C^\sigma_{\rm QF}(t) &=\frac{\hbar}{2\pi}\int{\rm d}\omega\, e^{\sigma i \omega t} J\Fsuper(\omega),\label{Cqf-Fermions}\\
    C^{\sigma}_{\rm QS}(t) &=-\frac{\sigma}{\pi}\int{\rm d}\omega\, e^{\sigma i \omega t}
      J\Fsuper(\omega)(\omega-\mu) \mathcal{F}(\omega-\mu),\label{Cqs-Fermions}
\end{align}
with $\mu$ the chemical potential expressed in frequency units. The fermionic analogue of the squared radius of gyration is\footnote{Equation~(\ref{tanhexpression}) can be obtained by a static path-integral average, analogous to $\mathcal{R}^2(\omega) = \frac{1}{N}\langle\sum_{j}(q_j-Q_0)^2\rangle_{\rm rp}$. For the antiperiodic path, the spring matrix $K_{j\,j'} = 2\delta_{j\,j'} - \delta_{j\,j'+1}- \delta_{j+1\,j'}$ is modified to $\tilde{K}_{jj'} = {K}_{jj'} + 2(\delta_{j1}\delta_{j'N}+\delta_{j'1}\delta_{jN})$, reversing the sign of the coupling across the imaginary-time boundary. The corresponding average is $\frac{1}{N}\langle\sum_j q_j^2\rangle$ without subtraction of the centroid. This mapping applies to the Gaussian environment considered here.}
\begin{align}
    \mathcal{F}(\omega) &= \frac{\hbar}{2\omega}\tanh\frac{\beta\hbar\omega}{2}\nonumber\\
    &= \frac{2}{\beta}\sum_{n=1}^\infty \frac{1}{\omega^2 + {\omega_n\Fsuper}^2},
    \label{tanhexpression}
\end{align}
with the fermionic Matsubara frequencies
\begin{align}
    \omega_n\Fsuper = \frac{(2n-1)\pi}{\beta\hbar}.\label{FermFreqs}
\end{align}
There is no zero mode and hence no counterpart to the bosonic classical contribution $C_{\rm class}(t)$ in \eqn{CclassB}.

The function $\mathcal{F}(\omega)$ can thus be interpreted as the mean-square fluctuation about the origin of paths with antiperiodic, rather than periodic, imaginary-time boundary conditions. Although this analogy with the bosonic radius of gyration does not extend directly to Matsubara dynamics, the static analogy is all that is required for the A4 fitting procedure.

At high temperatures, both $\mathcal{R}^2(\omega)$ and $\mathcal{F}(\omega)$ vanish, whereas at low temperatures both tend to $\hbar/(2|\omega|)$ for non-zero $\omega$. More importantly, their pole expansions have identical forms, differing only in the Matsubara frequencies. We can therefore apply the same A4 fitting procedure to $\mathcal{F}(\omega)$, giving the expansion
\begin{align}
    \mathcal{F}(\omega) \approx \mathcal{F}_{\rm A4}(\omega) = k_0 + \sum_{n=1}^N\frac{k_n}{\omega^2+\eta_n^2}.
\end{align}
\subsection{\label{widthexplanation}Choice of poles and computational efficiency}
The aim of the above pole expansions is to minimise the computational cost of calculating the reduced system dynamics. In HEOM, this cost depends not only on the number of poles in the expansion but also on their locations in the complex plane. It is this second consideration that motivates the restriction to purely imaginary poles in A4.

For the standard triangular truncation of the hierarchy,\cite{ishizakiQuantumDynamicsSystem2005,tanimuraStochasticLiouvilleLangevin2006} the width $W$ is the number of distinct auxiliary modes, and the depth $L$ is the maximum total excitation level. The number of auxiliary density operators (ADOs) in bosonic HEOM is
\begin{align}
    N_{\rm ADOs}\Bsuper(W,L) = \frac{(W+L)!}{W!L!},
\end{align}
and in fermionic HEOM, at the maximum depth required to exactly simulate system dynamics, $L=W$, it is\cite{hanExactTruncationTier2018}
\begin{align}
    N_{\rm ADOs}\Fsuper(W) = 2^W.
\end{align}
The computational cost is thus highly sensitive to $W$; we assume that the hierarchy is converged with respect to $L$, and that similar depths are required for different decompositions, as observed in the calculations reported here.

In Appendix~\ref{heomwidthjustification} we show that an expansion with $N_{\rm \mathbbm{R}}$ real and $N_{\rm \mathbbm{C}}$ complex exponents gives, for a bosonic bath with displacement coupling,\footnote{The derivation uses the simplest form of HEOM, but a compact expansion remains advantageous in more elaborate formulations, such as that of Ref.~\onlinecite{liHiddenGaugeFreedom2026}.}
\begin{align}
    W\Bsuper = 2N_{\rm \mathbbm{C}} + N_{\rm \mathbbm{R}}.
\end{align}
For the particle-exchange coupling of \eqn{HI-fermions}, by contrast,
\begin{align}
    W\Fsuper = 2(N_{\rm \mathbbm{C}} + N_{\rm \mathbbm{R}}),
\end{align}
where the exponents are counted in one branch of the kernel ($C^-(t)$ in \eqn{Cminus}). The same expression applies to bosonic particle-exchange coupling with paired kernel expansions.

Purely imaginary poles (real exponents), as used in Matsubara,\cite{tanimuraTimeEvolutionQuantum1989} Pad\'e\cite{huCommunicationPadeSpectrum2010,huPadeSpectrumDecompositions2011} and A4\cite{huntExploitingPathintegralRadius2026} decompositions of the Bose distribution, thus halve the width contribution of the expansion for bosonic displacement coupling, but not for particle-exchange coupling. This additional advantage is absent in wavefunction-based methods such as HOPS,\cite{suessHierarchyStochasticPure2014} as can be seen by applying the argument of Appendix~\ref{heomwidthjustification} to the path-integral derivation of NMQSD.\cite{strunzLinearQuantumState1996,diosiNonMarkovianQuantumState1998}

In developing a more efficient fitting procedure, we therefore retain the restriction to purely imaginary poles, although the computational advantage of doing so depends on the form of the system--bath coupling and the method used to calculate the dynamics.

\section{\label{iA4intro}Improved version of  the A4 method}
In this section we describe the modifications to A4 that constitute the iA4 method. Since the fitting procedure is the same for bosonic and fermionic statistics, we use $K(\omega)$ to denote either \RG or \FW, referring to it as the `pole function',
\begin{align}
     K(\omega) =\frac{2}{\beta}\sum_{n=1}^\infty\frac{1}{\omega^2 + \omega_n^2}
\end{align}
for $\omega_n\in\{\omega_n\Bsuper,\omega_n\Fsuper\}$, depending on whether bosonic or fermionic statistics are being fitted.
\subsection{Symmetry constraints in fitting\label{ia4-symmetry}}
We first note that we can write the pole function as
\begin{align}
  K(\omega) = \mathcal{P}(\omega^2),
\end{align}
where 
\begin{align}
  \mathcal{P}(x) = \frac{2}{\beta}\sum_{n=1}^\infty\frac{1}{x + \omega_n^2}
\end{align}
This means that if we perform numerical fitting of $\mathcal{P}(x)$ on the transformed domain $x=\omega^2$, the even symmetry of $K(\omega)$ is analytically enforced.
Following the AAA fit of the function,
\begin{align}
  \mathcal{P}(x) \approx z_0 + \sum_{n=1}^N \frac{z_n}{x-\xi_n},
\end{align}
we project the poles onto the imaginary axis by setting $\eta_n = \sqrt{-{\rm Re}[\xi_{n}]}$, giving poles at $\pm i\eta_n$ in the frequency domain. We find that $|{\rm Im}[\xi_{n}]|\ll|{\rm Re}[\xi_{n}]|$, to an even larger extent than observed in the original A4 method, providing an improved initial guess for the pole structure of the approximant.
\subsection{Weighted optimisation\label{ia4-weighted}}
Since $K(\omega)$ enters the memory kernels through the integrals in \eqnn{bosonicCQS}{Cqs-Fermions}, there is little point in fitting it accurately in frequency regions that contribute negligibly to these integrals. We can therefore improve the efficiency of A4 by weighting the fit according to the contribution of each frequency to the memory kernel.

Methods that fit the entire memory kernel, such as free-pole HEOM\cite{xuTamingQuantumNoise2022} and related schemes,\cite{tangExtendedHierarchyEquation2015,ikedaGeneralizationHierarchicalEquations2020,nakamuraHierarchicalSchrodingerEquations2018,chenUniversalTimedomainProny2022,duanZerotemperatureLocalizationSubOhmic2017} take account of the spectral density automatically. To incorporate this feature into A4, we define the weight function
\begin{align}
    \mathcal{W}\Bsuper(\omega) = \omega J\Bsuper(\omega),\label{W-bosons}
\end{align}
for bosonic baths. For fermionic baths, shifting the integration variable in \eqn{Cqs-Fermions} according to $\omega\to\omega+\mu$ gives the weight function
\begin{align}
    \mathcal{W}\Fsuper(\omega) = \omega J\Fsuper(\omega+\mu).\label{W-fermions}
\end{align}
We incorporate these weight functions into the AAA algorithm to reduce the fitting errors in frequency regions that contribute most to the memory kernel. When fitting $\mathcal{P}(x)$ on the transformed grid, we use the corresponding weights $\mathcal{W}(\sqrt{x})$. This requires the magnitude of the weight function to be symmetric about $\omega=0$. This is always the case for bosonic baths, but for fermionic baths it holds only if $J\Fsuper(\mu+\omega)=J\Fsuper(\mu-\omega)$, i.e.\ if the spectral density is symmetric about the chemical potential. Otherwise, we fit $K(\omega)$ on the original frequency grid, including both positive and negative frequencies. The weighted algorithm is summarised in Appendix~\ref{wAAA} and reduces to the original AAA algorithm when $\mathcal{W}(\omega)=1$.
\subsection{Optimisation of the pole positions}
In the original A4 method, the pole positions obtained by projecting the AAA poles onto the imaginary axis are held fixed, and a linear least-squares fit is used to determine the coefficients of the expansion. Here, we use these pole positions as initial estimates for a nonlinear least-squares fit, in which both the coefficients and the pole positions are optimised.

The fitting procedure can be simplified considerably by noting that the coefficients enter the expansion linearly, whereas the pole positions enter nonlinearly. For any given set of pole positions, the optimal coefficients can therefore be obtained by linear least-squares fitting, leaving only the pole positions to be optimised nonlinearly. This procedure, known as variable projection, is described in Appendix~\ref{weightedvarpro}. We use the same weights as in the AAA fit and retain the initial linear least-squares fit if the nonlinear optimisation fails to improve it.

The iA4 algorithm thus consists of two stages:
\begin{enumerate}
  \item Obtain initial estimates of the imaginary pole positions by a weighted AAA fit of $\mathcal{P}(x)$ on a dense, quadratically spaced grid over $x\in[0,\omega_{\rm lim}^2]$, followed by projection as described in Sec.~\ref{ia4-symmetry}. For asymmetric weights, fit $K(\omega)$ on the original frequency grid, as described in Sec.~\ref{ia4-weighted}.
  \item Refine the pole positions and expansion coefficients by weighted least-squares fitting of $K(\omega)$ using variable projection.
\end{enumerate}

For both bosonic and fermionic baths, we assess the accuracy of the memory-kernel fit using the normalised squared error
\begin{align}
    {\rm D}\!\left[S_x\right] = \frac{\int{\rm d}\omega\, \left|S_x(\omega)-S_{\rm exact}(\omega)\right|^2}{\int{\rm d}\omega\, |S_{\rm exact}(\omega)|^2},
    \label{convergencecriteria}
\end{align}
where $S_x(\omega)$ and $S_{\rm exact}(\omega)$ are the Fourier transforms of the fitted and exact memory kernels, respectively. Fourier transformation leaves this relative error unchanged, provided the integration ranges are sufficiently large. We evaluate the error over the same frequency range as the AAA fit, but on a finer grid to resolve any oscillations in the fit (see the supplementary material).

The iA4 implementation takes as input the spectral density poles, inverse temperature and chemical potential (where applicable), and returns a fit to a specified error tolerance $\delta_{\rm tol}$ or number of terms.

 \section{\label{results}Results}
 \subsection{\label{bosonicresults}Bosonic baths}
 For the bosonic examples, we compare iA4 with a representative of the class of methods that fit the entire memory kernel,\cite{xuTamingQuantumNoise2022,chenUniversalTimedomainProny2022,takahashiHighAccuracyExponential2024} namely AAA refined by variable projection (VP-AAA). Whereas iA4 retains the spectral density $J(\omega)$ and fits only the radius of gyration \RG, VP-AAA fits the bath spectral function,
 \begin{align}
    S(\omega) = \frac{1}{2\pi}\int{\rm d}t \,C(t)\, e^{i\omega t}, \label{sbeta}
 \end{align}
 where $C(t)$ is defined in \eqn{bosonicCexpansion}. The initial AAA poles are refined by variable projection (see Appendix~\ref{weightedvarpro}) to give the expansion
 \begin{align}
    S(\omega)\approx S^{[K]}(\omega) = z_0 + \sum_{k=1}^{2K} \frac{z_k}{\omega-\xi_k},
 \end{align}
 $z_k,\xi_k\in\mathbbm{C}$. Inverse Fourier transformation of this expression gives the approximate memory kernel used in the HEOM calculations.

 In all the cases tested, the VP-AAA fit was more accurate than the initial AAA fit. The VP-AAA expansion generally contains complex exponential terms, giving a hierarchy width of $W\VPAAAsuper = 2K$ for a $K$-term expansion (see Sec.~\ref{widthexplanation}). We use the same error measure and frequency grid for both methods.
 
 \subsubsection{Single-pole spectral density}
 We consider the symmetric spin-boson model, with system Hamiltonian
\begin{align}
    \hat{H}_{\rm s} = E_0\,\hat{\sigma}_x
\end{align}
where we set the energy scale $E_0/\hbar=0.04\,\text{fs}^{-1}$ (corresponding to $212.35\,\text{cm}^{-1}$). The bath is of overdamped Drude-Lorentz form,
\begin{align}
    J\Bsuper(\omega) = \frac{\eta \gamma \omega}{\gamma^2 + \omega^2},
\end{align}
with $\eta = \gamma = E_0$. The system--bath coupling operator is $\hat{s}=\hat{\sigma}_z$, and the initial state is $\hat{\rho}_s(0)=\left|1\right>\!\!\left<1\right|$.
 For this spectral density, the HEOM width generated for the iA4 method with $N$ terms in the expansion of \RG is $W\iafoursup = N + 1$, where the extra term is due to the purely imaginary spectral pole.

\begin{figure}
    \centering
    \includegraphics[width=\columnwidth]{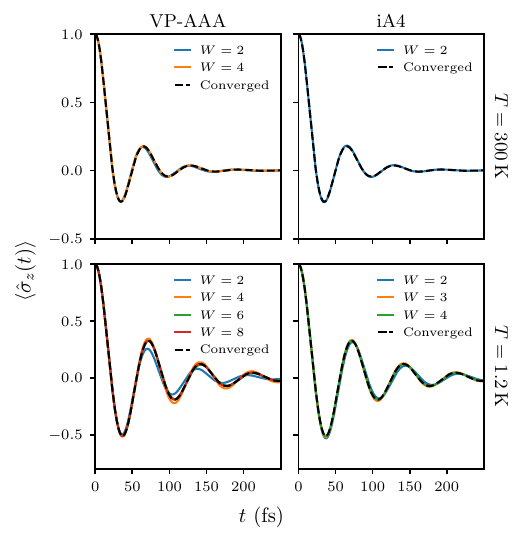}
    \caption{Convergence of the spin-boson dynamics for a Debye bath with respect to the HEOM hierarchy width $W$, using VP-AAA (left) and iA4 (right), at temperatures of $300$ and $1.2$~K. The numerically exact results (black dashed lines) were obtained using iA4 with $\delta_{\rm tol}=10^{-8}$ (VP-AAA gave the same results). Note the smaller hierarchy widths required by iA4.}
    \label{debyecomparision}
\end{figure}

 Figure~\ref{debyecomparision} compares the convergence of the dynamics with respect to the hierarchy width $W$ for the two methods. At $300$~K, iA4 gives results indistinguishable on the scale of the figure from the converged results with $W=2$, whereas VP-AAA requires $W=4$. At $1.2$~K, larger widths are needed for both methods, but iA4 again converges with a substantially smaller width. Similar behaviour was found for all other parameter ranges tested. These results illustrate the advantage of fitting the quantum statistics in terms of purely imaginary poles when the spectral density has just one pole.
 \subsubsection{Multi-pole spectral densities: FMO models}
 To investigate how far this advantage persists as the number of spectral density poles increases, we consider the FMO models of Kreisbeck \etal,\cite{kreisbeckLongLivedElectronicCoherence2012} which use spectral densities of the form
 \begin{align}
    J\Bsuper(\omega) = \sum_{k=1}^M \frac{2\lambda_k\gamma_k\Omega_k^2\omega}{(\omega^2-\Omega_k^2)^2 + \gamma_k^2\omega^2},
\end{align}
with $M\in\{3,11\}$. We use the $7$-site model of Ref.~\onlinecite{kreisbeckLongLivedElectronicCoherence2012}, in which each site is coupled to an identical, independent bath. In this setting, HEOM widths are even more sensitive to the number of poles in the expansion. The VP-AAA expansion is not constrained to retain the individual poles of the spectral density, and gives $W\VPAAAsuper = 7\times 2K$. For iA4, by contrast, $W\iafoursup = 7(N + 2M)$, suggesting that for large $M$, full-kernel-fitting methods can become more efficient due to their ability to approximate $C(t)$ without explicitly retaining every pole of $J(\omega)$.

\begin{figure}
  \centering
  \includegraphics[width=\columnwidth]{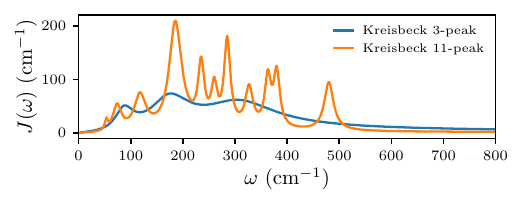}
  \caption{The three- and eleven-mode spectral densities $J(\omega)$ of Ref.~\onlinecite{kreisbeckLongLivedElectronicCoherence2012}, used to model the Fenna--Matthews--Olson (FMO) complex.}
  \label{fmo_sd_comparison}
\end{figure}

\begin{figure}
  \centering
  \includegraphics[width=\columnwidth]{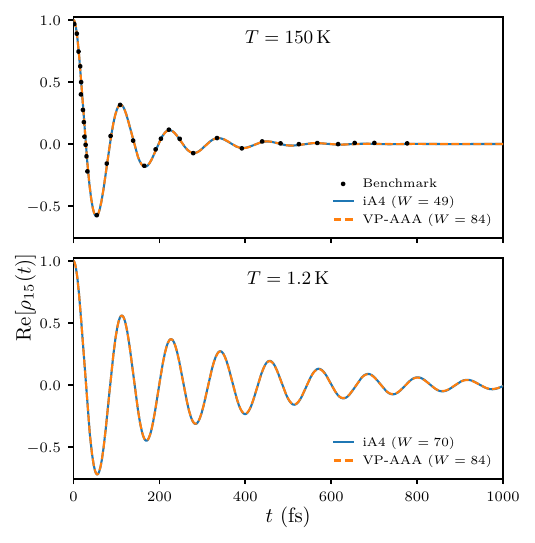}
  \caption{Time evolution of the electronic coherence ${\rm Re}[\rho_{15}(t)]$ in the three-mode FMO model at $150$ and $1.2$~K. The total widths $W$ are given in the legends and are converged with respect to numerically exact results\cite{exactnote}. The benchmark results at $150$~K are taken from Ref.~\onlinecite{kreisbeckLongLivedElectronicCoherence2012}. }
  \label{fmo3_coherence_comparsion}
\end{figure}

For the three-mode spectral density, shown in Fig.~\ref{fmo_sd_comparison}, we compare the dynamics of the electronic coherence ${\rm Re}[\rho_{15}(t)]$ at $150$ and $1.2$~K (Fig.~\ref{fmo3_coherence_comparsion}). The lower temperature provides a more demanding test of the decomposition methods, and also results in longer-lived electronic coherence, consistent with the trend reported in Ref.~\onlinecite{kreisbeckLongLivedElectronicCoherence2012}. At $150$~K, we benchmark the dynamics against the GPU-HEOM results of that reference. For both temperatures, iA4 requires a smaller HEOM width than VP-AAA, despite the minimum width of $7\times 2\times 3=42$ imposed by the spectral density.

\begin{figure}
\centering
\includegraphics[width=\columnwidth]{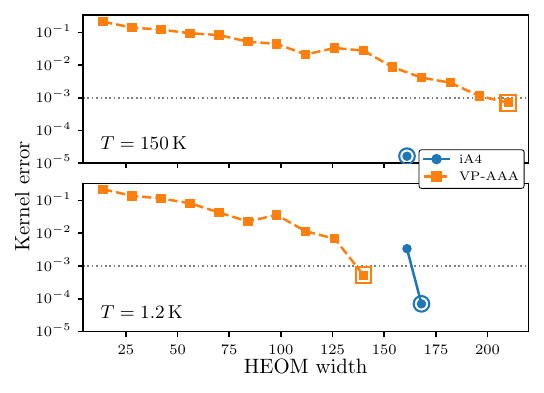}
\caption{Convergence of the memory-kernel expansions with respect to the total HEOM width for the eleven-mode FMO model at $150$ and $1.2$~K. The normalised squared error is defined in Eq.~(\ref{convergencecriteria}). The horizontal dashed lines indicate the error tolerance $\delta_{\rm tol}=10^{-3}$.}
\label{fmo11_TCF_convergencecomparison}
\end{figure}

\begin{figure}
  \centering
  \includegraphics[width=\columnwidth]{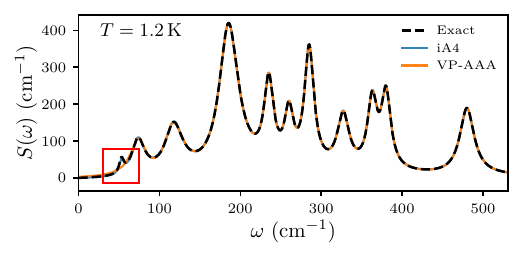}
  \caption{Comparison of the iA4 and VP-AAA fits of the bath spectral function $S(\omega)$ for the eleven-mode FMO model at $1.2$~K, with both fits converged to $\delta_{\rm tol}=10^{-3}$. The red box highlights a spectral peak missed by VP-AAA but retained by iA4.}
  \label{fmo11_AAAmessup}
\end{figure}

We next consider the more highly structured eleven-mode FMO spectral density, for which we compare only the kernel fits, converging them to a tolerance $\delta_{\rm tol}=1\times10^{-3}$. Figure~\ref{fmo11_TCF_convergencecomparison} compares the convergence of iA4 and VP-AAA for two temperatures. The eleven modes of the spectral density contribute $22$ to the hierarchy width per bath, and the first iA4 result plotted includes one additional pole, giving a width per bath of $23$. Despite this disadvantage, at $150$~K iA4 converges with a smaller hierarchy width than VP-AAA, requiring only a single additional pole. At $1.2$~K, however, the VP-AAA expansion is more compact, with an especially sharp convergence in the last iteration. Closer inspection of these results shows that VP-AAA misses one of the smaller spectral peaks, as shown in the red box in Fig.~\ref{fmo11_AAAmessup}.\footnote{Peak removal was also observed for standard AAA, and so is not an artefact of the variable-projection refinement.}

The ability to smooth out spectral features that contribute little to the memory kernel is a potential advantage of fitting the spectral function directly, allowing more compact expansions for highly structured spectral densities. However, care must be taken to ensure that the fitting tolerance is sufficiently tight to retain those features that influence the dynamics. Methods that fit the quantum statistics separately, such as iA4, Pad\'e and Fano decompositions, retain all the features of $J(\omega)$ by construction.

 \subsection{\label{fermionicresults}Fermionic baths}
In contrast to the bosonic comparisons above, we now compare two methods that fit the quantum statistics separately from the spectral density: iA4 and the barycentric spectrum decomposition (BSD) method of Dan \etal{} (Ref.~\onlinecite{danEfficientLowtemperatureSimulations2023}), with the AAA fit refined by variable projection (VP-BSD). In all tests we have run, variable projection improvement of BSD has led to the same or improved efficiency in both fit and dynamics. Rather than fitting the two Fermi kernels independently, which would increase the hierarchy width\cite{takahashiHighAccuracyExponential2024} and could violate the symmetry relating the two Fermi distributions, Dan \etal{} fit the `symmetric Fermi function' 
\begin{align}
    \label{sym-ferm-func}
    f^s(\omega) = \frac{1}{1+e^{\beta\hbar(\omega-\mu)}} - \frac{1}{2},
\end{align}
expressed here in the notation of this paper.\footnote{We used the identity $\Gamma(\omega) = 2\hbar J\Fsuper(\omega)$, substituted $\omega=\epsilon/\hbar$, and expressed the chemical potential as a frequency.}
The correlation functions of \eqn{fermionicCexpansion} are calculated as
\begin{align}
    C^\sigma(t) = \frac{\hbar}{\pi}\int{\rm d}\omega\,e^{\sigma i\omega t} J\Fsuper(\omega)\left[\frac{1}{2} + \sigma f^s(\omega)\right],\label{csihmafromfs}
\end{align}
using the expansion
\begin{align}
    f^s(\omega)  &\approx \tilde{f}_{[K]}^s(\omega) =  \sum_{k=1}^{2K}\frac{z_k}{\omega-\xi_k},\label{AAAfsexpansion}
\end{align}
together with a rational decomposition of $J(\omega)$. The function fitted in BSD is related to the Fermi pole function fitted in iA4 by
\begin{align}
    f^s(\omega) =  - \frac{1}{\hbar}(\omega-\mu) \mathcal{F}(\omega-\mu).\label{fermi-pole-relation}
\end{align}

The two fitting procedures thus differ in three respects. First, iA4 fits $\mathcal{F}(\omega-\mu)$ rather than $f^s(\omega)$. Second, iA4 imposes the even symmetry of $\mathcal{F}$ and restricts the poles of the shifted function to the imaginary axis. By \eqn{fermi-pole-relation}, the resulting approximation to $f^s(\omega)$ is antisymmetric about $\omega=\mu$ and vanishes at the Fermi level, irrespective of the number of poles in the expansion. VP-BSD does not impose this symmetry, although it could be imposed in a direct fit of $f^s(\omega)$. Third, iA4 uses the weighting function of \eqn{W-fermions}, whereas VP-BSD uses an unweighted fit.

 We consider the spinless single-impurity Anderson model (SIAM), with system Hamiltonian
 \begin{align}
    \hat{H}_{\rm s} = \epsilon_{\rm d}\hat{c}^\dagger\hat{c},
 \end{align}
 where $\epsilon_{\rm d}$ denotes the single-particle energy level relative to the bath Fermi level.
We use a simple Lorentzian spectral density with
\begin{align}
    J\Fsuper(\omega) = \frac{\Gamma \Omega^2}{\omega^2+\Omega^2}.
    \label{lorentzianSD}
\end{align}
We set all parameters relative to the energy scale $\Gamma/\hbar=0.04\,\text{fs}^{-1}$ (corresponding to $212.35\,\text{cm}^{-1}$), with $\epsilon_{\rm d}=0.5\Gamma$, $\Omega  =10\Gamma$ and $\mu=0$. We start with the impurity unoccupied, $\hat{\rho}_{\rm s}=\left|0\right>\!\!\left<0\right|$, and calculate the time-dependent occupation $\langle\hat{c}^\dagger\hat{c}(t)\rangle$.

For the spectral density of \eqn{lorentzianSD}, the HEOM width for iA4 is $W\iafoursup = 2N + 2$ for an $N$-pole decomposition of the Fermi pole function. For a given $K$ in \eqn{AAAfsexpansion}, the width is $W^{\text{[VP-BSD]}}_{K} = 2K + 2$.
Since purely imaginary poles do not reduce the hierarchy width for particle-exchange coupling (see Appendix~\ref{heomwidthjustification}), we expect a smaller gain in efficiency than for bosonic displacement coupling.

\begin{figure}
    \centering
    \includegraphics[width=\columnwidth]{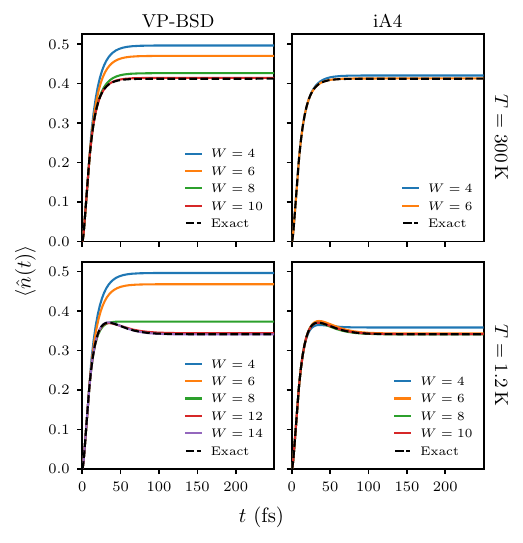}
    \caption{Convergence of the time-dependent occupation of the spinless Anderson impurity model with respect to the HEOM width $W$, using VP-BSD (left) and iA4 (right), at temperatures of $300$ and $1.2$~K. The exact results (black dashed lines) are obtained from Eq.~(\ref{siamnt-exact}), given in Appendix~\ref{siamnt-exact-derivation}.}
    \label{fermisiamfig}
\end{figure}

Figure~\ref{fermisiamfig} compares the convergence of the occupation with respect to the hierarchy width $W$. At $300$~K, iA4 gives a good approximation to the exact Green's function result with $W=4$ and is essentially converged on the scale of the figure at $W=6$, whereas VP-BSD requires $W=10$ to achieve comparable agreement. At $1.2$~K, iA4 again gives reasonably accurate dynamics with $W=4$, and the curves for $W=8$ and $10$ are close to the exact result. VP-BSD has difficulty resolving the sharp edge of $f^s(\omega)$ at this temperature and fails to generate a valid $W=10$ expansion, with the $W=12$ and $14$ results close to the exact curve. VP-BSD gives no valid $W=10$ fit because for this level of expansion, AAA places poles on the real frequency axis, corresponding to non-decaying exponentials, which cannot be propagated in the HEOM and are therefore discarded before the variable-projection refinement. The antisymmetry of the iA4 expansion of $f^s(\omega)$ may help to account for the accuracy of the steady-state occupation at small $W$.

Further work is needed to establish which of the above differences in the fitting procedures accounts for the better performance of iA4. Nevertheless, these results are encouraging.
 
\section{Conclusions\label{conclusions}}
We have developed further the A4 method for fitting the quantum statistics of a bath separately from its spectral density. The improved method (iA4) exploits the symmetry of the pole function, weights the fit by the spectral density and optimises the positions of the purely imaginary poles, at negligible additional cost relative to the calculation of the dynamics. We have also extended the method to fermionic baths and shown that the reduction in HEOM width resulting from the use of purely imaginary poles for bosonic displacement coupling does not occur for particle-exchange coupling.

The Debye and three-mode FMO calculations illustrate the efficiency of iA4 for baths with relatively few spectral poles, with the savings in hierarchy width becoming particularly significant at low temperatures and for systems coupled to multiple baths. As the number of spectral poles increases, methods that fit the entire kernel can become more efficient by combining poles and smoothing out spectral features, as illustrated by the eleven-mode FMO model at $1.2$~K. The improvements to A4 thus extend the range of spectral densities for which fitting the quantum statistics separately is advantageous.

The two approaches to decomposition should therefore be regarded as complementary. Since the cost of fitting the memory kernels is generally negligible compared with that of calculating the dynamics, several decomposition methods can readily be tested to establish which gives the smallest hierarchy width for a specified fitting accuracy, before converging the dynamics. For fermionic baths, the better performance of iA4 relative to VP-BSD (the variable-projection refinement of the method of Dan \etal, Ref.~\onlinecite{danEfficientLowtemperatureSimulations2023}) for a Lorentzian spectral density suggests that radius-of-gyration fitting may also be a useful addition to the decomposition methods available for these baths.

Further work is needed to establish the origin of the improvement for fermionic baths and to test iA4 for more structured fermionic spectral densities and in the wide-band limit. iA4 can be combined with more efficient variants of HEOM,\cite{liHiddenGaugeFreedom2026,shiEfficientPropagationHierarchical2018,faySimpleImprovedLow2022} and may also be useful in other open quantum dynamics methods, path-integral and semiclassical calculations,\cite{zengEconomizedPathIntegrals2026} linear-scaling electronic structure calculations,\cite{zellerApplicationComplexEnergy1982,goedeckerLinearScalingElectronic1999,linSIESTAPEXSIMassivelyParallel2014,ozakiContinuedFractionRepresentation2007} non-equilibrium Green's function methods,\cite{croyPropagationSchemeNonequilibrium2009,ozakiEfficientImplementationNonequilibrium2010} and finite-temperature many-body perturbation theory.\cite{bickersConservingApproximationsStrongly1989,zhangMinimalPoleRepresentation2024,zhangMinimalPoleRepresentation2025} Further numerical developments include converging the fits for different sites independently (which should benefit both methods) and combining iA4 with numerical decompositions of the spectral density.\cite{meierNonMarkovianEvolutionDensity1999,liuReducedQuantumDynamics2014}

\section*{Supplementary Material}

See the supplementary material for details of the frequency grids, the HEOM parameters and the convergence of the memory-kernel fits and dynamics. A Python implementation of iA4 for the decomposition of Bose and Fermi functions is available on GitHub.\cite{hunt2026iA4}

\section*{Acknowledgements}

ACH acknowledges a Doctoral Training Account (DTA) PhD studentship funded by the Engineering and Physical Sciences Research Council (EPSRC) and the Yusuf Hamied Fund, and additional support from Gonville and Caius College, University of Cambridge.
\section*{Author Declarations}
\subsection*{Conflict of Interest}
The authors have no conflicts of interest to disclose.
\subsection*{Author Contributions}
\noindent
\textbf{Andrew~C.~Hunt}: Conceptualization (equal); Formal analysis (lead); Investigation (supporting); Software (lead); Writing – original draft (lead); Writing – review \& editing (equal); Supervision (equal). \textbf{Katlyn~G.~Near}:  Formal analysis (supporting); Investigation (lead); Software (supporting); Writing – original draft (supporting); Writing – review \& editing (equal). \textbf{Stuart~C.~Althorpe}: Conceptualization (equal); Formal analysis (supporting); Investigation (supporting); Writing – review \& editing (equal); Supervision (equal).

\section*{Data Availability}
Data presented in the paper are available from the corresponding author upon reasonable request. The code used to perform the simulations is publicly available on GitHub.\cite{hunt2025Feom,hunt2026iA4}

\appendix
\section{\label{heomwidthjustification}Counting auxiliary modes in HEOM}
The hierarchy width $W$ is determined by the number of independent history functionals required to construct HEOM. Consider a bath correlation function expanded as
\begin{align}
    C(t)=\sum_{k=1}^K C_k(t),\qquad C_k(t)=c_k e^{-\gamma_k t},
    \label{Ct_splitup}
\end{align}
for $t>0$, with $c_k,\gamma_k\in\mathbb{C}$ and ${\rm Re}[\gamma_k]\geq0$. For particle-exchange coupling we expand both $C^-(t)$ and $C^+(t)$, with $\gamma_k^+=(\gamma_k^-)^*$ for the paired expansions considered here (see \eqnn{Cqf-Fermions}{Cqs-Fermions}). The influence functional factorises into $K$ factors $F_t^{[k]}$, one for each term (or pair of terms) in the expansion.

\subsection{Bosonic displacement coupling}
The single-mode influence functional is
\begin{align}
    F_t^{[k]}=\exp\left\{\frac{i}{\hbar}\int_0^t{\rm d}\tau\,
    (s_\tau-s_\tau')R_\tau^{[k]}\right\},
    \label{bosonFk}
\end{align}
where, using $C_k(-t)=C_k(t)^*$, the history functional is
\begin{align}
    R_t^{[k]}={}&\frac{i}{\hbar}\int_0^t{\rm d}\tau\,
    \left[c_ks_\tau e^{-\gamma_k(t-\tau)}\right.\nonumber\\
    &\left.\qquad-c_k^*s_\tau'e^{-\gamma_k^*(t-\tau)}\right].
    \label{bosonRk}
\end{align}
Differentiating $F_t^{[k]}$ introduces $R_t^{[k]}$ into the equation of motion. If $\gamma_k$ is real, differentiation of $R_t^{[k]}$ gives the closure relation
\begin{align}
    \partial_t R_t^{[k]}=-\gamma_k R_t^{[k]}+\frac{i}{\hbar}(c_ks_t-c_k^*s_t').
\end{align}
If $\gamma_k$ is complex, we instead require two history functionals $R_{\rm f}$ and $R_{\rm b}$, corresponding to the two terms in \eqn{bosonRk}, with
\begin{align}
    \partial_t R_{\rm f}&=-\gamma_k R_{\rm f}+\frac{i}{\hbar}c_k s_t,\\
    \partial_t R_{\rm b}&=-\gamma_k^* R_{\rm b}-\frac{i}{\hbar}c_k^*s_t'.
\end{align}
Real and complex exponents thus contribute one and two auxiliary modes respectively, giving $W\Bsuper=N_{\rm \mathbbm{R}}+2N_{\rm \mathbbm{C}}$.

\subsection{Fermionic particle-exchange coupling}
For fermionic HEOM (see Ref.~\onlinecite{jinExactDynamicsDissipative2008}), the path variables are Grassmann numbers. Each factor of the influence functional is a product $F_t^{[k+]}F_t^{[k-]}$, where
\begin{align}
    F_t^{[k\sigma]}=\exp\left\{\frac{i}{\hbar}\int_0^t{\rm d}\tau\,
    (s_\tau^{\overline{\sigma}}-{s_\tau^{\overline{\sigma}}}')R_\tau^{[k\sigma]}\right\}.
\end{align}
Here $\sigma\in\{+,-\}$ labels the two exchange channels, associated with $\hat{c}$ and $\hat{c}^\dagger$, and $\overline{\sigma}$ denotes the opposite sign. Using the conjugate pairing of the exponents, the history functional in each channel is
\begin{align}
    R_t^{[k\sigma]}={}&\frac{i}{\hbar}\int_0^t{\rm d}\tau\,
    \left[c_k^\sigma s_\tau^\sigma-(c_k^{\overline{\sigma}})^*{s_\tau^\sigma}'\right]
    \nonumber\\&\qquad\times e^{-\gamma_k^\sigma(t-\tau)},
\end{align}
with the closure relation
\begin{align}
    \partial_t R_t^{[k\sigma]}={}&-\gamma_k^\sigma R_t^{[k\sigma]}\nonumber\\
    &+\frac{i}{\hbar}\left[c_k^\sigma s_t^\sigma-(c_k^{\overline{\sigma}})^*{s_t^\sigma}'\right].
\end{align}
Even if the decay exponents coincide, the two history functionals involve different path variables and cannot in general be combined. Hence $W\Fsuper=2(N_{\rm \mathbbm{R}}+N_{\rm \mathbbm{C}})$, counting the exponents in one branch of the kernel. The same argument applies to bosonic particle-exchange coupling with paired kernel expansions.
\section{\label{wAAA}Weighted AAA algorithm}
The AAA algorithm of Nakatsukasa, S\`ete and Trefethen\cite{nakatsukasaAAAAlgorithmRational2018} approximates $f(z)$ on a grid $Z=\{z_1,\ldots,z_N\}$ using the barycentric form
\begin{align}
    r_m(z)=\frac{\displaystyle\sum_{j=1}^m w_j f(\tilde{z}_j)/(z-\tilde{z}_j)}
    {\displaystyle\sum_{j=1}^m w_j/(z-\tilde{z}_j)},
\end{align}
where $S=\{\tilde{z}_1,\ldots,\tilde{z}_m\}\subset Z$ is the set of support points, at which $r_m(\tilde{z}_j)=f(\tilde{z}_j)$. The barycentric coefficients $w_j$ are obtained from the right singular vector corresponding to the smallest singular value of the Loewner matrix.

In Alg.~\ref{alg:weightedaaa}, we modify AAA in three places: we select support points using the weighted error, multiply each row of the Loewner matrix by $\mathcal{W}(z_i)$ before singular value decomposition, and use the weighted maximum error in the stopping criterion. For $\mathcal{W}=1$, the algorithm reduces to the original AAA algorithm.
\begin{figure}[htbp]
\begin{minipage}{\linewidth}
\begin{algorithm}[H]
\caption{Weighted AAA algorithm}\label{alg:weightedaaa}
\begin{algorithmic}[1]
\algrenewcommand\algorithmicrequire{\textbf{Inputs:}}
\algrenewcommand\algorithmicensure{\textbf{Outputs:}}
\Require Sample set $Z = \{z_1, \dots, z_N\}$, target values $f(Z)$, weighting function $\mathcal{W}(Z)$, tolerance $\text{tol}$ and max iterations $m_{\max}$.
\vspace{0.3em}
\Ensure Support set $S$, barycentric weights $w$, rational approximant $r(z)$.
\vspace{0.3em}
\State Initialize $F \gets Z$, $S \gets \emptyset$, $r_0(z) \gets \text{mean}(f(Z))$.
\vspace{0.3em}
\For{$m=1,\dots,m_{\max}$}
    \State Select support point using weighted error: $z_{(m)} \gets$
    \Statex\qquad $ \arg\max_{z \in F} |[f(z) - r_{m-1}(z)]\mathcal{W}(z)|$.
\vspace{0.3em}
    \State Set $\tilde{z}_m\gets z_{(m)}$ and update the sets:
    \Statex\qquad $S \gets S \cup \{\tilde{z}_m\}$, \quad $F \gets F \setminus \{\tilde{z}_m\}$.
\vspace{0.3em}
    \State Form weighted Loewner matrix $A \in \mathbb{C}^{(N-m) \times m}$:
    \State \qquad $A_{ij} \gets \frac{\mathcal{W}({z}_i)[f({z}_i) - f(\tilde{z}_j)]}{{z}_i - \tilde{z}_j} \quad \text{for } {z}_i \in F, \; \tilde{z}_j \in S$.
\vspace{0.3em}
    \State Compute SVD $A = U \Sigma V^\dagger$ and set $w$ to the
    \Statex\qquad right singular vector corresponding to the smallest
    \Statex\qquad singular value.
\vspace{0.3em}
    \State Form $r_m(z) = \left. \sum_{j=1}^m \frac{w_j f(\tilde{z}_j)}{z -\tilde{z}_j} \right/ \sum_{j=1}^m \frac{w_j}{z - \tilde{z}_{j}}$.
    \State Compute weighted maximum error: $E_m \gets$
     \Statex\qquad$ \max_{z \in F} |[f(z) - r_{m}(z)]\mathcal{W}(z)|$.
\vspace{0.3em}
    \If{$E_m < \text{tol}$ \textbf{or} $m=m_{\max}$}
        \State \Return $S, w, r_m(z)$
    \EndIf
\EndFor
\end{algorithmic}
\end{algorithm}
\end{minipage}
\end{figure}
\section{\label{weightedvarpro}Variable projection}
\subsection{Refinement of imaginary pole positions (iA4)}
We apply variable projection\cite{DifferentiationPseudoInversesNonlinear,golubSeparableNonlinearLeast2003} to the weighted fit of
\begin{align}
    f_K(\omega)=\tilde{k}_0+\sum_{n=1}^K\frac{\tilde{k}_n}{\omega^2+\tilde{\eta}_n^2},
\end{align}
using the logarithms $\theta_n=\ln\tilde{\eta}_n$ of the positive pole parameters. On the grid $\Omega=\{\omega_1,\ldots,\omega_N\}$, define
\begin{align*}
    \Phi_{i0}&=\mathcal{W}(\omega_i),\qquad
    \Phi_{in}=\frac{\mathcal{W}(\omega_i)}{\omega_i^2+\tilde{\eta}_n^2},\\
    b_i&=\mathcal{W}(\omega_i)f(\omega_i),\qquad n=1,\ldots,K.
\end{align*}
The thin QR decomposition $\Phi=QR$ gives the least-squares coefficients and weighted residual
\begin{align}
    \tilde{k}=R^{-1}Q^\top b,\qquad r=\Phi\tilde{k}-b.
\end{align}
We use the Kaufman approximation\cite{olearyVariableProjectionNonlinear2013,kaufmanVariableProjectionMethod1975} to the Jacobian of $r$,
\begin{align}
    J=(I_N-QQ^\top)D,\qquad
    D_{in}=\frac{\partial\Phi_{in}}{\partial\theta_n}\tilde{k}_n.
\end{align}
This neglects a term proportional to the residual. Algorithm~\ref{alg:varpro} uses this Jacobian in the Levenberg--Marquardt update\cite{marquardtAlgorithmLeastSquaresEstimation1963,levenbergMethodSolutionCertain1944} and retains the initial fit if the refinement does not improve it.
\FloatBarrier
\begin{figure}[htbp]
\begin{minipage}{\linewidth}
\begin{algorithm}[H]
\caption{Weighted variable projection}\label{alg:varpro}
\begin{algorithmic}[1]
\algrenewcommand\algorithmicrequire{\textbf{Inputs:}}
\algrenewcommand\algorithmicensure{\textbf{Outputs:}}
\Require Grid $\Omega$, target values $f(\Omega)$, weights $\mathcal{W}(\Omega)$, initial pole parameters $\eta$, damping parameter $\lambda>0$, tolerance $\text{tol}$ and max iterations $p_{\max}$.
\Ensure Refined pole parameters $\tilde{\eta}$ and linear coefficients $\tilde{k}$.
\State Set $\theta\gets\ln\eta$ and $b_i\gets\mathcal{W}(\omega_i)f(\omega_i)$.
\For{$p=0,\ldots,p_{\max}$}
    \State Set $\tilde{\eta}\gets\exp(\theta)$ and form $\Phi$ as above.
    \State Compute thin QR decomposition $\Phi=QR$.
    \State Solve $R\tilde{k}=Q^\top b$ and set $r\gets\Phi\tilde{k}-b$.
    \If{$p=0$}
        \State Store initial coefficients $k\gets\tilde{k}$ and error $E_0\gets\|r\|_2^2$.
    \EndIf
    \If{$\|r\|_2<\text{tol}$ \textbf{or} $p=p_{\max}$}
        \State \textbf{break}
    \EndIf
    \State Form $D\in\mathbb{R}^{N\times K}$, with
    \Statex\qquad $D_{in}\gets\frac{-2\mathcal{W}(\omega_i)\tilde{\eta}_n^2\tilde{k}_n}{(\omega_i^2+\tilde{\eta}_n^2)^2}$.
    \State Set $J\gets D-Q(Q^\top D)$.
    \State Solve $(J^\top J+\lambda I_K)\Delta\theta=-J^\top r$.
    \If{$\|\Delta\theta\|_2<\text{tol}$}
        \State \textbf{break}
    \EndIf
    \State Update $\theta\gets\theta+\Delta\theta$.
\EndFor
\If{$\|r\|_2^2\le E_0$}
    \State \Return $\tilde{\eta},\tilde{k}$
\Else
    \State \Return $\eta,k$ \Comment{Revert to the initial fit}
\EndIf
\end{algorithmic}
\end{algorithm}
\end{minipage}
\end{figure}
\subsection{\label{vpaaa_explanation}Refinement of AAA fits (VP-AAA and VP-BSD)}
For VP-AAA and VP-BSD, we refine the AAA approximation to a real-valued function $f(x)$,
\begin{align}
  f(x) \approx f_{\rm K}(x) = z_0 + \sum_{k=1}^{2K} \frac{z_k}{x-\xi_k},
\end{align}
using the same variable projection procedure. Assuming simple poles in complex-conjugate pairs, we write
\begin{align}
  f_{\rm K}(x) = k_0 + \sum_{k=1}^{K}
    \frac{u_k(x-\sigma_k) + v_k\omega_k}{(x-\sigma_k)^2+\omega_k^2}
  ,\label{paridbasis}
\end{align}
where $\sigma_k=\mathrm{Re}[\xi_k]$ and $\omega_k=-\mathrm{Im}[\xi_k]>0$ for the lower-half-plane poles, $u_k=2\mathrm{Re}[z_k]$, $v_k=2\mathrm{Im}[z_k]$ and $k_0=z_0$. This form ensures that the fit remains real on the real axis.

We follow Alg.~\ref{alg:varpro} with $\mathcal{W}=1$, replacing the basis functions by those multiplying $k_0$, $u_k$ and $v_k$ in \eqn{paridbasis} (omitting the constant for VP-BSD). The nonlinear parameters are $\sigma_k$ and $\ln\omega_k$; the column of $D$ for each nonlinear parameter $\theta_j$ is $(\partial\Phi/\partial\theta_j)\tilde{k}$. The remaining steps are unchanged.
\section{\label{siamnt-exact-derivation}Exact occupation of the noninteracting SIAM}
For the initially factorised system--bath state used here, the time-dependent occupation follows from the general results of Jin \textit{et al.}\cite{jinNonequilibriumQuantumTheory2010} (their Eqs.~(A.9), (B.5) and (B.6)). Specialising to a single level coupled to one reservoir and setting $\hbar=1$ gives
\begin{align}
    \label{siamnt-exact}
     \langle\hat{n}(t)\rangle = &\left|G^{\rm R}(t)\right|^2\!\! \langle\hat{n}(0)\rangle
    \\&
     + \int{\rm d}\omega\, S^+(\omega)\left|\int_0^t{\rm d}\tau\, G^{\rm R}(\tau)e^{i\omega \tau}\right|^2,
     \nonumber
\end{align}
where $\hat{n}=\hat{c}^\dagger\hat{c}$ and $S^+(\omega)=(2\pi)^{-1}\int {\rm d}t\,e^{-i\omega t}C^+(t)$, with $C^+(t)$ given by \eqn{csihmafromfs}. The retarded propagator in the convention $G^{\rm R}(0^+)=1$ is
\begin{align}
    G^{\rm R}(t) = \frac{i}{2\pi}\int{\rm d}\omega\,\frac{e^{-i\omega t}}{\omega-\epsilon_{\rm d}-\Sigma^{\rm R}(\omega)+i\eta},
\end{align}
with the self-energy
\begin{align}
    \Sigma^{\rm R}(\omega) = \frac{1}{\pi}\int{\rm d}\omega'\,\frac{J\Fsuper(\omega')}{\omega-\omega'+i\eta},
\end{align}
where $\eta\to0^+$. We use the spectral density of \eqn{lorentzianSD} and set $\langle\hat{n}(0)\rangle=0$ for the calculations in Sec.~\ref{fermionicresults}.
\FloatBarrier
\section*{References}
\bibliography{refs}

\end{document}


\title{Supplementary Information: Improved efficiency for bosonic and fermionic open-quantum calculations: further exploitation of radius-of-gyration fitting}

\author{Andrew C.\ Hunt}
\email[]{ach221@cam.ac.uk}
\author{Katlyn G.\ Near}
\author{Stuart C.\ Althorpe}
\affiliation{Yusuf Hamied Department of Chemistry, University of Cambridge, Lensfield Road, Cambridge, CB2 1EW, United Kingdom}

\date{\today}

\maketitle
\section{Automatic Frequency Grid Selection\label{sec:automatic_gridspec}}

To generate a support grid to fit the BCF, minimizing the need for manual parameter tuning, we use the spectral density $J(\omega)$ and thermal bath parameters ($\beta, \mu$). We use units such that $[\beta\hbar\omega] = 1$ (unitless). All of the grids used are equally spaced. We also always assume a grid that is centered at $\omega=0$ with $\omega\in[-\omega_{\rm lim},\omega_{\rm lim}]$ (or $[0,\omega_{\rm lim}]$ when fitting in $x=\omega^2$, giving a quadratically spaced grid in 
$x$).
\subsection{Grid limit}
We first specify the decay tolerance $\delta_{{\rm decay}}$, and define $\ell = -\ln \delta_{{\rm decay}}$. This parameter sets only the extent of the frequency grid, and is distinct from the error tolerance $\delta_{\rm tol}$ of the main text. In all simulations we choose $\delta_{{\rm decay}}=1\times 10^{-2}$.
From this parameter, we select the upper frequency domain cutoff $\omega_{\rm phys\_base}$ as the maximum of three physical thresholds:
\begin{enumerate}
    \item \textbf{Resonant Feature Cutoff ($\omega_{{\rm spec}}$):} Captures sharp spectral peaks in $J(\omega)$ by extending beyond the dominant pole locations by five times their spectral widths:
    \begin{equation}
        \omega_{{\rm spec}} = \max_k \left( |{\rm Re}(p_k)| + 5 |{\rm Im}(p_k)| \right)
    \end{equation}
    where $p_k$ are the complex poles of $J(\omega)$.
    
    \item \textbf{Asymptotic Spectral Tail Truncation ($\omega_{{\rm decay}}$):} Estimates the asymptotic high-frequency decay exponent $p$ (where $J(\omega) \sim \omega^{-p}$) by identifying the lowest-order moment $M_m = \sum_k c_k p_k^m$ with a non-vanishing normalized ratio ($|M_m| / \sum_k |c_k| |p_k|^m > 10^{-4}$), setting $p = m + 1$. The tail truncation limit is:
    \begin{equation}
        \omega_{{\rm decay}} = \omega_{{\rm spec}} \, e^{\ell/p}
    \end{equation}

    \item \textbf{Thermal Decay Limit ($\omega_{{\rm thermal}}$):} Guarantees that the quantum statistical factor (Bose or Fermi distribution $\sim e^{-\beta(\omega - \mu)}$) has decayed below $\delta_{{\rm decay}}$:
    \begin{equation}
        \omega_{{\rm thermal}} = |\mu| + \frac{\ell}{\beta}
    \end{equation}
\end{enumerate}
The base frequency upper bound is then set to $\omega_{\rm phys\_base} = \max(\omega_{{\rm spec}}, \, \omega_{{\rm thermal}}, \, \omega_{{\rm decay}})$.
\subsection{Granularity}
To ensure all spectral features and thermal (Matsubara) fluctuations are fully resolved, the base frequency grid step $\Delta\omega_{\rm phys\_base}$ is chosen as the minimum characteristic energy scale:
\begin{equation}
    \Delta\omega_{\rm phys\_base} = \min \left( \min_k |{\rm Im}(p_k)|, \, \frac{\pi}{\beta} \right)
\end{equation}
We require two step sizes: ${\rm d}\omega_{{\rm lim}}$, the support granularity and  ${\rm d}\omega_{{\rm ref}}$, the integral support granularity on which the $L^2$ norm is calculated. We calculate both by scaling $\Delta\omega_{\rm phys\_base}$. For our calculations, we use ${\rm d}\omega_{{\rm lim}}=0.3\Delta\omega_{\rm phys\_base}$ and ${\rm d}\omega_{{\rm ref}}=0.1\Delta\omega_{\rm phys\_base}$.
\section{Bath correlation function convergence}
\subsection{Debye--Drude}
\begin{figure}[htbp]
    \centering
    \includegraphics[width=0.8\textwidth]{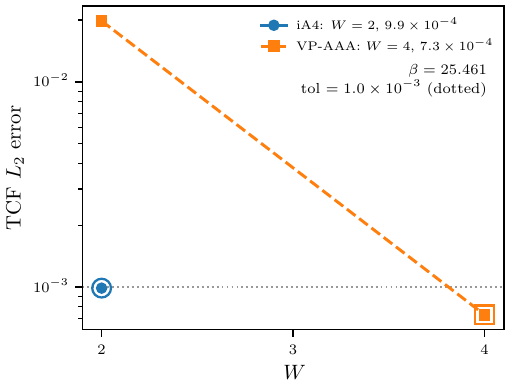}
    \caption{Error in the iA4 and VP-AAA fits of the BCF as a function of the hierarchy width $W$, at $T=300$~K.}
    \label{debyedrude300K}
\end{figure}

\begin{figure}[htbp]
    \centering
    \includegraphics[width=0.8\textwidth]{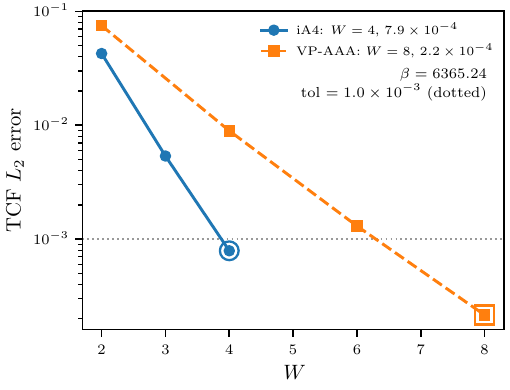}
    \caption{Error in the iA4 and VP-AAA fits of the BCF as a function of the hierarchy width $W$, at $T=1.2$~K.}
    \label{debyedrude1.2K}
\end{figure}

We compare the convergence of the iA4 and VP-AAA fits of the BCF as the number of poles is increased. Figure~\ref{debyedrude300K} shows the convergence at $T=300$~K (equivalently, $\beta\hbar=25.461$~fs), and Fig.~\ref{debyedrude1.2K} at $T=1.2$~K ($\beta\hbar=6365.24$~fs).

\section{HEOM parameters\label{sec:heomparams}}
Table~\ref{tab:heomparams} lists the parameters used in the HEOM calculations of the main text. The equations were propagated using the short iterative Arnoldi (SIA) method for the bosonic baths and the fourth-order Runge--Kutta (RK4) method for the fermionic bath. For the bosonic baths, the constant term in the pole expansion gives a contribution to the memory kernel proportional to $\delta(t)$, which was included as a Markovian terminator. No terminator was needed for the fermionic bath, since this contribution vanishes for the Lorentzian spectral density.

\begin{table}[htbp]
\caption{Parameters used in the HEOM calculations: hierarchy depth $L$, timestep ${\rm d}t$ and propagation time $t_{\rm max}$.}
\label{tab:heomparams}
\begin{ruledtabular}
\begin{tabular}{lllccccc}
Model & $T$ (K) & Method & $L$ & ${\rm d}t$ (fs) & $t_{\rm max}$ (fs) & Integrator & Terminator \\
\hline
Spin-boson (Debye) & 300 & iA4, VP-AAA & 7 & 0.25 & 250 & SIA & yes \\
 & 1.2 & iA4, VP-AAA & 6 & 0.25 & 250 & SIA & yes \\
Three-mode FMO & 150 & iA4 & 4 & 0.5 & 1000 & SIA & yes \\
 & 150 & VP-AAA & 3 & 0.5 & 1000 & SIA & yes \\
 & 1.2 & iA4, VP-AAA & 4 & 0.5 & 1000 & SIA & yes \\
SIAM & 300, 1.2 & iA4 & 2 & 0.25 & 250 & RK4 & no \\
 & 300, 1.2 & VP-BSD & 2 & 0.03125 & 250 & RK4 & no \\
\end{tabular}
\end{ruledtabular}
\end{table}

For some of the three-mode FMO calculations (VP-AAA at $150$~K, and all calculations with $W\geq77$ at $1.2$~K), the cost was reduced by exploiting the fact that the seven site baths are identical and independent. An orthogonal transformation of the baths, $\hat{V}_k=\sum_{j=1}^{7}O_{kj}\left|j\right>\!\!\left<j\right|$ with $O_{1j}=1/\sqrt{7}$, gives seven equivalent baths, the first of which couples to the system through a multiple of the identity and therefore has no effect on the reduced dynamics. Only the remaining six baths need to be included in the hierarchy. The widths $W$ quoted here and in the main text are those of the original seven baths; the number of modes propagated was $6W/7$.

\section{Convergence of the three-mode FMO dynamics\label{sec:fmoconv}}
Table~\ref{tab:fmoconv} gives the errors in the memory kernel and in the electronic coherence ${\rm Re}[\rho_{15}(t)]$ for the three-mode FMO model. Both are normalised squared errors. The kernel error is ${\rm D}$, as defined in the main text. The error in the dynamics is
\begin{equation}
    \frac{\sum_i\left|{\rm Re}[\rho_{15}(t_i)]-{\rm Re}[\rho_{15}^{\rm ref}(t_i)]\right|^2}{\sum_i\left|{\rm Re}[\rho_{15}^{\rm ref}(t_i)]\right|^2},
\end{equation}
where the sum is over $0\leq t_i\leq1000$~fs in steps of $1$~fs, and the reference at each temperature is the calculation with the smallest kernel error.

\begin{table}[htbp]
\caption{Normalised squared errors in the memory kernel and in ${\rm Re}[\rho_{15}(t)]$ for the three-mode FMO model. The calculations shown in the main text are marked with an asterisk.}
\label{tab:fmoconv}
\begin{ruledtabular}
\begin{tabular}{llccc}
$T$ (K) & Method & $W$ & Kernel error & Dynamics error \\
\hline
150 & iA4 & 49* & $3.3\times10^{-4}$ & $1.6\times10^{-5}$ \\
 & VP-AAA & 84* & $1.2\times10^{-4}$ & $5.1\times10^{-7}$ \\
 & VP-AAA & 98 & $5.9\times10^{-5}$ & reference \\
\hline
1.2 & iA4 & 56 & $7.8\times10^{-4}$ & $6.4\times10^{-4}$ \\
 & iA4 & 70* & $1.4\times10^{-5}$ & $3.9\times10^{-5}$ \\
 & iA4 & 77 & $2.3\times10^{-6}$ & $3.0\times10^{-6}$ \\
 & iA4 & 84 & $3.8\times10^{-7}$ & reference \\
 & VP-AAA & 56 & $2.8\times10^{-4}$ & $4.3\times10^{-4}$ \\
 & VP-AAA & 70 & $5.8\times10^{-5}$ & $1.7\times10^{-4}$ \\
 & VP-AAA & 84* & $9.1\times10^{-6}$ & $7.4\times10^{-7}$ \\
\end{tabular}
\end{ruledtabular}
\end{table}